\documentclass[trackchanges,twocolumn]{aastex701}
\usepackage{caption}
\usepackage[export]{adjustbox}

\begin{document}

\title{Storms are Brewing in Orion: Substellar Dipper Candidates in the Orion Nebula Cluster}

\author[orcid=0009-0004-7835-3356]{Matson C. Garza}
\affiliation{Center for Astrophysics,  Harvard \& Smithsonian, 60 Garden Street, Cambridge, MA 02138, USA}
\email[show]{matson.garza@cfa.harvard.edu}

\author[orcid=0000-0001-7246-5438]{Andrew Vanderburg}
\altaffiliation{Alfred P.~Sloan Research Fellow}
\affiliation{Center for Astrophysics,  Harvard \& Smithsonian, 60 Garden Street, Cambridge, MA 02138, USA}
\email{andrew.vanderburg.astro@gmail.com}  

\author[orcid=0000-0002-9521-9798]{Mary Anne Limbach}
\email{}
\affiliation{Department of Astronomy, University of Michigan, Ann Arbor, MI 48109, USA} 
\email{mlimbach@umich.edu}

\author[0009-0008-5864-9415]{Brooke Kotten}
\altaffiliation{NSF Graduate Research Fellow}
\affiliation{Department of Astronomy, University of Michigan, Ann Arbor, MI 48109, USA}
\email[]{bkotten@umich.edu}

\author[orcid=0000-0001-7493-7419]{Melinda Soares-Furtado}
\affiliation{Department of Physics, University of Wisconsin--Madison, 1150 University Avenue Madison, WI 53706, USA}
\affiliation{Wisconsin Center for Origins Research, University of Wisconsin--Madison, 475 N Charter St, Madison, WI 53706, USA}
\affiliation{Department of Astronomy,  University of Wisconsin--Madison, 475 N.~Charter St., Madison, WI 53706, USA}
\email{mmsoares@wisc.edu}

\author[orcid=0000-0003-2015-5029]{Allison M. McCarthy}
\affiliation{School of Physics, Trinity College Dublin, The University of Dublin, Dublin 2, Ireland}
\email{MCCARA45@tcd.ie}

\author[0000-0001-8943-9148]{Reza Ashtari}
\affiliation{Johns Hopkins APL, 11100 Johns Hopkins Rd, Laurel, MD 20723, USA}
\email{reza.ashtari@jhuapl.edu}

\author[0009-0002-2901-8661]{Kaylee Barrera}
\affiliation{Center for Astrophysics,  Harvard \& Smithsonian, 60 Garden Street, Cambridge, MA 02138, USA}
\email{kbarrera@fas.harvard.edu}

\author[orcid=0000-0002-4592-8799, sname={Capistrant}]{Benjamin K.~Capistrant}
\affiliation{Department of Astronomy, University of Florida, 211 Bryant Space Science Center, Gainesville, FL 32611, USA}
\email{bcapistrant@ufl.edu}

\author[0000-0001-5365-4815]{Aarynn L. Carter}
\affiliation{Space Telescope Science Institute, 3700 San Martin Drive, Baltimore, MD 21218, USA}
\email{aacarter@stsci.edu}

\author[0000-0003-1863-4960]{Matthew De Furio}
\affiliation{Department of Astronomy, The University of Texas at Austin, 2515 Speedway, Stop C1400, Austin , TX 78712, USA}
\email{defurio@utexas.edu}

\author[0000-0003-4557-414X]{Kyle Franson}
\altaffiliation{NHFP Sagan Fellow}
\affiliation{Department of Astronomy and Astrophysics, University of California, Santa Cruz, Santa Cruz, CA 95064, USA}
\email{kfranson@ucsc.edu}

\author[orcid=0009-0000-5553-3291]{Maggie Ju}
\affiliation{Department of Physics, University of Wisconsin--Madison, 1150 University Avenue Madison, WI 53706, USA}
\affiliation{Wisconsin Center for Origins Research, University of Wisconsin--Madison, 475 N Charter St, Madison, WI 53706, USA}
\email{mju22@wisc.edu}

\author[0000-0001-7615-6798]{James G. Rogers}
\affiliation{Institute of Astronomy, University of Cambridge, Madingley Road, Cambridge CB3 0HA, United Kingdom}
\email{jr2011@cam.ac.uk}

\author[0000-0003-0489-1528]{Johanna M. Vos}
\affiliation{School of Physics, Trinity College Dublin, The University of Dublin, Dublin 2, Ireland}
\email{johanna.vos@tcd.ie}

\author[0000-0003-3008-1975]{Mikayla J. Wilson}\altaffiliation{NSF Graduate Research Fellow}
\affiliation{Department of Astronomy and Astrophysics, University of California, Santa Cruz, Santa Cruz, CA 95064, USA}
\email[]{mijawils@ucsc.edu}

\begin{abstract}

We report on the results of a search for substellar dippers in the GO 8155 JWST/NIRCam Orion Nebula Cluster observations. Light curves for F250M (and F162M when available) were obtained by fitting a synthetic \texttt{stPSF} model to the time series of JWST images. Out of 252 unsaturated sources, we classified 24 as dipper candidates. Fifteen of these exhibited the complex hour-scale substructure common in more massive, classical YSO dippers, while the remaining nine lacked this structure but had an anomalously high peak-to-trough amplitude ($\geq 10\%$). These ``smooth" dipper candidates have precedents in the dipper literature, but may also be a result of incomplete phase coverage or other astrophysical mechanisms like rotational modulation.
For dual-band objects, we conducted a color-magnitude variation analysis. Some objects exhibit a linear trend consistent with extinction by small dust grains, although without more data this trend is also consistent with rotationally modulated atmospheric variability from spots or clouds; others show unexplained bluing or extreme reddening during dips. Our identified dipper candidates span a large mass range, from $\sim 50\ M_\mathrm{\rm J}$ brown dwarfs to the first planetary-mass objects ($\sim 7\ M_{\rm J}$) showing such behavior. These objects provide a window into planet and brown dwarf formation and raise a number of questions to be answered by follow-up characterization.

\end{abstract}


\section{Introduction} 
\label{sec:introduction}

Anomalously dimming young stars have a long history of study. From the 1990s, two broad categories have been recognized: UXORs, named for their prototype UX Ori \citep{Herbst1994}, exhibit high-amplitude, long-timescale dimming events, while ``dippers,'' represented by the prototype AA Tau \citep{Bouvier1999,Bouvier2003}, exhibit smaller ($\sim$10--50\%) dimming events on timescales of a few days or less that are consistent with closely orbiting circumstellar material. 
Dipper-like dimming also occurs among main-sequence stars, whose variability, in the absence of a primordial disk, is instead attributed to transiting dust or exocometary debris \citep{Boyajian2016,Rappaport2018,Ansdell2019}. 
Here we focus on the young, disk-bearing class, which makes up the large majority of known cases.

The prevalence of this young population became clear with a survey of the cluster NGC~2264, which established dippers as a major subcategory ($\geq$28\%) of classical T Tauri stars \citep{Alencar2010}. 
This survey provided supporting evidence that dipper behavior around young stars is associated with near-infrared excess originating from an inner disk. The working theory at the time for their high incidence was that a magnetically-induced warp in the inner disk wall increases the range of inclinations at which orbiting dust can obscure the stellar photosphere.

Building on this picture, the Coordinated Synoptic Investigation of NGC~2264 (``CSI 2264'') program \citep{Cody2014} placed the study of dipper variability on a quantitative footing, defining the periodicity and asymmetry metrics ($Q$ and $M$) now commonly used to categorize variability beyond simple starspot or atmospheric modulation in young stellar and substellar objects. Under this scheme, sources are classified in two dimensions: as periodic, quasiperiodic, or aperiodic based on $Q$, and as bursting, symmetric, or dipping based on $M$.

CSI 2264 established that the bursts observed in some light curves are driven by accretion since these stars have large ultraviolet excesses and strong H$\alpha$ emission, the standard signatures of active accretion \citep{Stauffer2014}. \citet{Stauffer2016} subsequently proposed that symmetric, stochastic variability could arise from numerous short-duration accretion bursts. 

Accretion in these systems is magnetospheric, and the same magnetohydrodynamics (MHD) of the star--disk interaction that channels material onto the star also governs dipper morphology. 
Drawing on MHD theory and simulations (see \citealt{Romanova2015} for a comprehensive review), \citet{McGinnis2015} interpreted quasiperiodic and aperiodic dippers as signatures of stable and unstable accretion regimes, respectively. In the stable regime, a warp connects to each magnetic pole of the star via an accretion column, and this long-lived, corotating structure occults the photosphere on a regular cadence to produce quasiperiodic dips.
In the unstable regime, multiple accretion tongues connect to the star at random azimuths, so the dusty material crossing the line of sight is disordered and the resulting dips are aperiodic \citep{Romanova2015}. 
Some stars transition between these two regimes, with AA Tau itself a well-known example, showing that dipper morphology can evolve rapidly \citep{McGinnis2015}.

One difficulty with the warped inner disk model, however, was the occurrence rate of dippers seemed surprisingly high given that dipping requires a near edge-on viewing geometry to bring the warp across the line of sight \citep{Stauffer2015}, yet dipper discs are not found to be preferentially edge-on \citep{Ansdell2016, Ansdell2020}.
Over the last decade, a slight modification to the model alleviated this tension by noting that the accretion column connected to the warp entrains evaporating dust as it approaches the star, allowing dipper-like behavior to be observed down to inclinations as low as 45$^\circ$ \citep{Bodman2017, Nagel2024}. 
Recently, \citet{Freitas2026} found direct evidence in favor of the MHD warped inner disk model by observing the expected phase alignment between the magnetic dipole (via Zeeman--Doppler imaging), the obscuring inner disk warp, the redshifted absorption lines of an accretion column, and an emission line presumably caused by an accretion shock.

Surveys have begun to map the demographics of the dipper population across a range of stellar masses and evolutionary states \citep[e.g.,][]{MoralesCalderon2011,Ansdell2016K2,Rodriguez2017,Hedges2018,Cody2018,Froebrich2018,Roggero2021,Moulton2023,Mas2026}.
One of the largest of these programs, a TESS-based census \citep{Capistrant2022} conducted as a blind search of light curves rather than a survey targeting known star-forming regions, identified 293 dipper stars (234 new candidates) and reinforced the youth and disk connection of the class. 
They found a typical source age below 5\,Myr, an age distribution peaking near 2\,Myr, and infrared excesses generally consistent with circumstellar disks. 
These samples also show that dipper occurrence depends on stellar mass, comprising 14\% of classical T Tauri stars in NGC~2264 overall but rising to 35\% for stars with masses between $0.7$ and $2.0\,M_{\odot}$ \citep{McGinnis2015}, although the scarcity of dippers at other spectral types may partly reflect detection biases \citep{Hedges2018}.

However, the occurrence and properties of dipper variability remain poorly constrained at the stellar--substellar boundary, and even more so in the planetary-mass regime, where there are no existing constraints. Only a small number of brown dwarf dippers have been reported: \citet{Scholz2015} identified at least two young Upper Sco brown dwarfs with light-curve signatures consistent with disk eclipses and accretion, \citet{Moore2019} found recurring dips in two brown dwarfs on timescales comparable to their rotation periods, and earlier monitoring by \citet{Cody2011} identified a young brown dwarf with irregular variability suggestive of variable obscuration by dusty material. The few existing detections leave it unclear if the mechanisms established for T Tauri stars extend into the substellar regime, and thus additional substellar samples are needed to test how dipper morphology, periodicity, and disk-related variability change in the lower mass regime.
If the magnetospheric mechanism does extend to substellar masses, several changes are expected.
The lower luminosities and faster rotation of brown dwarfs place the dust sublimation and corotation radii closer to the star, so dipper variability should recur on shorter timescales, while weaker/more complex magnetic fields and lower accretion rates could plausibly shift the population toward aperiodic, obscuration-dominated morphologies. A measured dipper occurrence rate comparable to that of T Tauri stars would suggest that the same star--disk interaction operates into the substellar (and even planetary-mass) regime, whereas a marked departure would point to a change in mechanism.

In this paper, we use time-resolved JWST/NIRCam imaging of the inner Orion Nebula Cluster (ONC) from program GO~8155 \citep{Limbach2026} to search for dipper variability among young low-mass stars, brown dwarfs, and planetary-mass objects (GO~8155 constructed light curves for sources down to a lower mass limit of $\sim2\ M_{\rm J}$ and an approximate age of 1\,Myr \citealt{Limbach2026}). We detect dipper-like variability into the planetary-mass regime, identifying candidates with inferred masses as low as $\sim7\,M_{\rm Jup}$, substantially below the brown-dwarf masses ($\geq 20 M_{\rm J}$) at which disk-associated dipping has previously been reported \citep{Cody2011,Scholz2015,Moore2019}. The presence of dipper-like behavior around such low-mass objects is not surprising given the detection of multiple circumplanetary disks in recent years \citep{Keppler2018,Haffert2019,Benisty2021,Cugno2024,Hoch2025}. 

This paper is organized as follows. In Section~\ref{sec:observations} we describe the JWST/NIRCam GO~8155 observations, dipper candidate identification criteria, and color-magnitude analysis procedure. In Section~\ref{sec:results}, we present the results of our search and comment on the two subclasses of dipper morphology observed (complex and smooth). In Section~\ref{sec:discussion}, we explore alternative explanations for our complex and smooth dipper candidates, conduct a color-variation analysis for our eight objects with high-quality dual-band light curves, report the findings of a search for IR excess, and suggest potential avenues for future exploration of these objects. Finally, in Section~\ref{sec:conclusion} we provide an overview of our findings and pose unanswered questions that merit further investigation. Appendices \ref{sec:residuals} and \ref{sec:lightcurves} present a brief analysis of residuals and additional dipper candidate light curves, respectively.

\section{Observations and Methods}
\label{sec:observations}
In September 2025, GO~8155 observed the inner Orion Nebula Cluster (ONC) with JWST/NIRCam for two 18-hour visits separated by 29.5 hours. Most objects were observed only in the F250M filter ($2.412-2.595\,\mathrm{\mu} m$), as F162M ($1.542-1.713\,\mathrm{\mu} m$) covered just a quarter of the full $128\times128\arcsec$ field. 
For more details regarding this program's observations, see the overview paper by \citet{Limbach2026}.
We performed a first visual inspection (described in Section \ref{subsec:identification}) of all of the light curves from GO 8155 using the Orion Moon Gazer \texttt{OMG} light curves generated by \citet{Limbach2026}. Then, once we had identified dipper candidates, we reduced the light curves for those targets using the PSF fitting pipeline described in Section \ref{psflightcurve}. 

\subsection{Dipper identification}
\label{subsec:identification}

Given that no single quantitative criterion identifies dippers, we visually inspected all the 252 unsaturated light curves and applied the following working definition for dipper candidates: dimming amplitudes of roughly 10--50\%, dips lasting on the order of a day, and/or hour-scale substructure.
The targets we identified generally fell into two morphological categories: one resembling the stellar population of dippers --- characterized by complex dip structures at a variety of amplitudes --- and the other exhibiting smooth, high-amplitude dips with no visible substructure. After this first pass, we formalized these findings into simple criteria for our final classification:
\begin{itemize}
    \item Complex dipper candidates: objects with light curves containing short-timescale ($\sim1-2$ hours) substructure not uniquely attributable to flares \citep[e.g., STORM 65;][]{Ju2026} or transits \citep[e.g., STORM 58;][]{Ashtari2026, Vanderburg2026}.
    \item Smooth dipper candidates: objects with light curves without short-timescale substructure but with an anomalously large measured peak-to-trough amplitude \citep[arbitrarily defined as $\geq 10\%$, although there is precedent for this cutoff;][]{Hedges2018}. Extended sources are required to show this amplitude within a single visit. These extended objects' poor PSF fits are sensitive to slight inter-visit differences and initial fit conditions; as a result, they can exhibit unphysical flux jumps between visits that mimic large peak-to-trough amplitudes.
\end{itemize}

Once a target was identified as a possible dipper candidate, the amplitude was estimated as the difference between the highest peak and lowest trough value. This difference was calculated in the F250M light curves, as well as in F162M when available. The resulting dipper candidates were classified as either smooth or complex, though some complex dipper candidates met the high peak-to-trough amplitude criterion as well.

\subsection{Light curve reduction pipeline}\label{psflightcurve}

After identifying the dipper candidates, we produced the light curves used for analysis in the rest of this paper by a different method than the \texttt{OMG} pipeline used in \citet{Limbach2026}. The slight differences in pointing between the two visits introduced flux jump systematics between visits for a small number of objects. Furthermore, the algorithm used by \texttt{OMG} to calibrate visit-to-visit flux offsets faced difficulties when other bright sources or extended emissions were present. Examining pixel-by-pixel light curves, we determined that unphysical flux jumps were rare (17 known occurrences), and exhibited true flux offsets no greater than $\sim 5\%$ --- significantly below our dipper cutoff of 10\%. 

To assess the sensitivity of these and other systematic effects to the reduction method (and potentially mitigate them) we developed an additional point spread function (PSF) fitting pipeline to construct lightcurves. Due to JWST's exceptional PSF stability, synthetic PSFs can be reliably generated by the \texttt{stPSF} package (formerly WebbPSF; \citealt{stPSF}). By fitting synthetic PSFs and a flat background surface brightness to each integration, one can extract time-series photometry for each source. Light curves produced using this reduction are also presented in other papers in this series, where it is referred to as the \texttt{stPSF} reduction method.

Our input data were the same $80 \times 80$ pixel \texttt{*rateints.fits} datacube cutouts analyzed by the \texttt{OMG} pipeline. These cutouts were produced for each object, filter and visit. Approximate object locations were first determined by eye before small recentering corrections were made; for more details on the production of these cutouts, see \citet{Limbach2026}. From these larger cutouts, only a central $13\times13$ pixel sub-cutout was used for PSF fitting in order to minimize contamination from other sources in the larger $80\times80$ pixel field of view.

To perform our fits, we first supplied each source's approximate detector position, NIRCam filter, and observation time to \texttt{stPSF}.
We then fit the background surface brightness, source flux, and position by minimizing the chi-square statistic using the nonlinear least-squares solver \texttt{mpfit} \citep{Markwardt2009}; for the chi-square calculation, variances were taken directly from the datacube's ERR array. 
To expedite the fitting process, we pre-computed a $20\times20$ grid of $4\times$ oversampled PSFs spanning offsets of $-1$ to $+1$ pixel from the approximate source position; each PSF was itself $20\times20$ pixels. We then linearly interpolated simulated PSFs from this grid as necessary. A PSF grid was computed for each object location, visit, and filter. For occasions when fitting required PSFs at greater offsets (due to an initial position error of $>1$ pixel, rather than source motion), we took the fractional part of the pixel offset for interpolation (for our purposes, the JWST PSF does not significantly change under small integer pixel offsets). Telegraphic pixels, when identified by eye in individual pixel light curves, were masked out prior to fitting. After the initial fit was completed, the median fitted parameters for each object were then used to initialize a second fit in order to improve performance. To build the light curves, for each object we took the fitted time-series brightnesses across both visits and normalized them by their common mean; no outliers were rejected. The resultant light curves for our dipper candidates (including time-series background brightnesses and source offsets) can be accessed from the following Zenodo repository: \dataset[doi.org/10.5281/zenodo.24696737]{https://doi.org/10.5281/zenodo.24696737}. Note that the final light curves for one object, STORM 70, were instead produced via the OMG pipeline \citep{Limbach2026} due to this object's extended nature; please see \citet{Limbach2026} for these data.

This reduction pipeline provided an independent check on the results and systematic effects of other pipelines while producing light curves with a precision on par with the best aperture photometry methods (see \citealt{Ashtari2026} for a light curve comparison for one non-dipper object, STORM 58). This is one of the first uses of \texttt{stPSF} to construct light curves from JWST data \citep[see also][]{Shaw2025}, and we note that the technique seems promising given the precision achieved here. A search for crosstalk interference revealed no offending sources (see \citealt{Vanderburg2026} for details on this check method).

\subsection{Color-magnitude analysis}
\label{sec:methods:cma}

For dippers, flux dips are closely correlated with color changes. This is a natural consequence of dipper behavior arising from extinction from small circumstellar dust grains, which produce stronger extinction at shorter wavelengths. This correlation has been detected since the original discovery of the classical dipper phenomenon \citep{Bouvier1999, Bouvier2003, McGinnis2015, Bredall2020}. Dust absorption predicts a linear relationship between color and extinction in magnitude space. This follows directly from the exponential attenuation of light by dust. Consider a dust cloud with column density $\sigma$ and absorption cross sections $k_P$ and $k_Q$ for two bands P and Q, respectively. For a beam of light obscured by this cloud, fractions $\exp(-k_P\sigma)$ and $\exp(-k_Q\sigma)$ will be transmitted; in magnitude space, this corresponds to brightness decreases $\Delta \textrm{P}=\frac{2.5}{\ln(10)}k_P\sigma$ and $\Delta \textrm{Q}=\frac{2.5}{\ln(10)}k_Q\sigma$.

The color-magnitude slope (hereafter, the ``color slope") is then a constant depending only on the intrinsic properties of the occulting dust cloud:

\begin{equation}
\label{eqn:colorslope}
\frac{\Delta (\textrm{P} - \textrm{Q})}{\Delta \textrm{P}} = \frac{\Delta \textrm{P} - \Delta \textrm{Q}}{\Delta \textrm{P}} = \frac{k_P-k_Q}{k_P} \equiv m
\end{equation}

For dual-band objects identified as dipper candidates, we plot $\Delta (\textrm{F162M} - \textrm{F250M})$ against $\Delta\textrm{F162M}$ in magnitude space to search for such linear trends. Following \citet{Bredall2020}, we then compare the slope of these trends to the reddening expected from grains with sizes typical for the interstellar medium (ISM). A detection of a less intense reddening slope implies obscuration by the larger, evolved dust grains one expects in the vicinity of a young (sub)stellar object. Using empirically determined F162M and F250M extinction coefficients from \citet{WangChen2024} for the average reddening curve ($\alpha = 1.98$), we compute the expected ISM reddening slope to be $m_\mathrm{ISM} \approx 0.58$.

\begin{figure*}[]
\centering
\includegraphics[width=\textwidth]{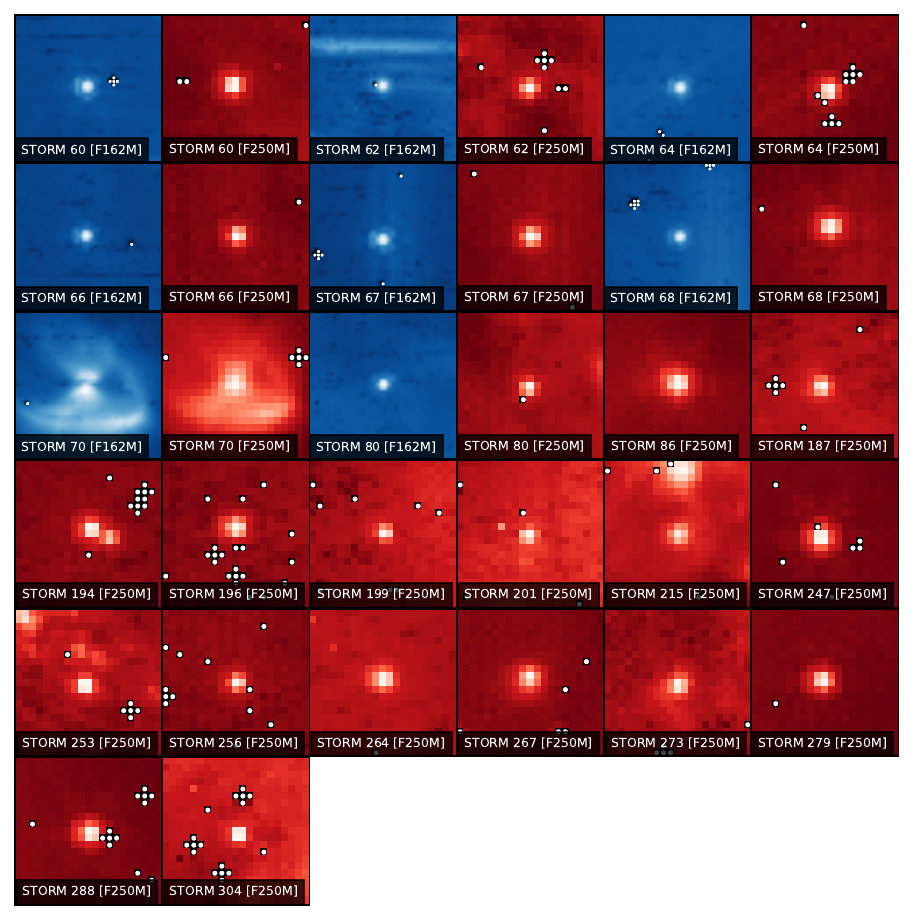}
\caption{GO~8155 cutouts of candidate dipper sources for Visit 1 (taken as the median over all integrations); Visit 2 observations do not qualitatively differ. The specified object for each cutout is the source closest to its center. The colormaps are on a logarithmic scale; bad pixels are denoted by black pixels containing white dots. F162M cutouts are $21\times21$ pixels, while F250M cutouts are $11\times11$ pixels because of the $2\times$ pixel scale difference between the F162M and F250M observations.}
\label{fig:dipper_cutouts}
\end{figure*}

\begin{deluxetable*}{lccccccc}
\digitalasset
\tablewidth{0pt}
\tablecaption{Dipper candidates identified in GO~8155 data \label{tab:dipper_catalog}}
\tablehead{
\colhead{Object} & \colhead{RA ($^\circ$)} & \colhead{DEC ($^\circ$)} & \colhead{Mass ($M_{\rm Jup}$)} & \colhead{F162M P-T} & \colhead{F250M P-T} & \colhead{LC Morphology} & \colhead{Notes}
}
\startdata
STORM 60  & 83.818350 & -5.386470 & $28.8^{+12.6}_{-11.4}$ & 11\% & 12\% & C & -- \\
STORM 62  & 83.817352 & -5.386388 & $32.4^{+14.5}_{-23.7}$ & 15\% &  8\% & S & -- \\
STORM 64  & 83.813992 & -5.389272 & $37.2^{+22.6}_{-20.7}$ & 16\% &  13\% & S & -- \\
STORM 66  & 83.813239 & -5.384698 & $24.3^{+11.0}_{-10.3}$ & 23\% & 16\% & S & -- \\
STORM 67  & 83.812818 & -5.389785 & $25.0^{+6.2}_{-6.3}$   & 11\% &  9\% & C & T \\
STORM 68  & 83.812493 & -5.387289 & $33.5^{+6.4}_{-8.4}$   & 42\% & 44\% & S & -- \\
STORM 70  & 83.808960 & -5.383660 & $58.5^{+12.8}_{-36.8}$ &  4\% &  4\% & C & T, P \\
STORM 80  & 83.806919 & -5.396878 & $9.3^{+3.8}_{-2.7}$    & 18\% & 12\% & C & F \\
STORM 86  & 83.807060 & -5.382288 & $8.5^{+6.5}_{-6.2}$    &  LQ  &  4\% & C & -- \\
STORM 187 & 83.817370 & -5.369792 & $29.2^{+13.8}_{-16.7}$ &  --  & 37\% & C & -- \\
STORM 194 & 83.819828 & -5.366283 & $17.6^{+33.8}_{-7.0}$  &  --  & 39\% & S & F \\
STORM 196 & 83.821359 & -5.369988 & $35.3^{+100.5}_{-9.6}$   &  --  &  8\% & C & F \\
STORM 199 & 83.819371 & -5.372204 & $12.4^{+4.4}_{-3.4}$   &  --  & 14\% & C & T \\
STORM 201 & 83.814911 & -5.371833 & $25.6^{+10.7}_{-10.5}$ &  --  & 18\% & C & T\\
STORM 215 & 83.814159 & -5.377771 & $7.2^{+30.4}_{-5.1}$   &  --  & 11\% & C & -- \\
STORM 247 & 83.832752 & -5.397666 & --                     &  --  &  7\% & C & -- \\
STORM 253 & 83.837540 & -5.364532 & $13.4^{+5.0}_{-3.6}$   &  --  & 13\% & C & F, T \\
STORM 256 & 83.838680 & -5.369182 & $25.9^{+11.9}_{-17.0}$ &  --  & 13\% & S & -- \\
STORM 264 & 83.825100 & -5.371701 & $19.7^{+7.0}_{-8.2}$   &  --  & 12\% & C & T \\
STORM 267 & 83.829742 & -5.375391 & --                     &  --  & 14\% & S & -- \\
STORM 273 & 83.820283 & -5.376109 & $7.1^{+3.2}_{-2.1}$    &  --  & 27\% & C & -- \\
STORM 279 & 83.836000 & -5.378106 & $24.0^{+11.6}_{-9.3}$ &  --  & 11\% & S & -- \\
STORM 288 & 83.832022 & -5.376176 & --                     &  --  &  6\% & C & -- \\
STORM 304 & 83.812226 & -5.372519 & --                     &  --  & 15\% & S & -- 
\enddata
\tablecomments{Values in the ``Mass" column were obtained through photometric retrievals and evolutionary model fits to GTO 1256 (and other) photometry, which is presented in \citet{Limbach2026}. Abbreviations: C = Complex, F = Flare present in light curve \citep{Ju2026}, LQ = Low Quality, P = Proplyd, S = Smooth, T = Transit candidate \citep{Kotten2026}.}
\end{deluxetable*}

\section{Results}
\label{sec:results}

In total, we identified 24 potential dippers out of the 252 unsaturated objects observed in this program; of these, 15 presented complex morphology, while 9 presented smooth morphology. However, we caution that these numbers should not be used to compute an occurrence rate for substellar dippers. \citet{Limbach2026} notes that roughly 100 of the light curves in our unsaturated sample may originate from small knots of nebulosity, but none of the objects considered in this paper appear to fall into this category. As such, using all 252 objects to compute occurrences could substantially underestimate the true dipper fraction. We also note that the dippers identified here are candidates and would need to be confirmed before robust occurrence statistics can be determined.

Cutouts of the GO~8155 Visit 1 data centered on the identified dipper candidates are shown in Figure \ref{fig:dipper_cutouts} and object properties including mass, peak-to-trough amplitudes, and classifications can be found in Table \ref{tab:dipper_catalog}. Our formal criteria for classifying each object as a complex or smooth dipper candidate are listed in Section \ref{subsec:identification}. Readers interested in the wider diversity of light curve morphologies present in GO 8155 are invited to explore the figures included in \citet{Limbach2026}.

\begin{figure}[]
\centering
\includegraphics[width=0.45\textwidth]{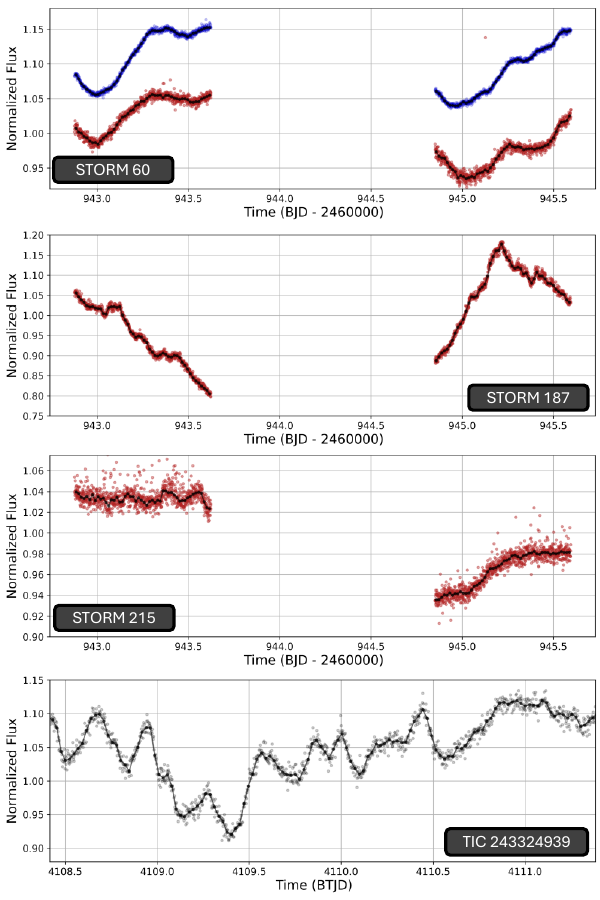}
\caption{Three STORM dipper candidates with a complex light curve morphology compared with one known TESS dipper \citep{Tajiri2020, Capistrant2022} with such a morphology; the TESS light curve was obtained through \texttt{Lightkurve}, a Python package for Kepler and TESS data analysis \citep{Lightkurve2018}. When available, the F162M data are plotted 10\% above the F250M data for easier distinction.}
\label{fig:selected_complex_dippers}
\end{figure}

\subsection{Classical (complex) dipper candidates}

Most stellar dipper light curves possess a somewhat fractal structure featuring large, broad dips with smaller dips occurring on shorter timescales. These smaller dips may be due to secondary accretion streams \citep{McGinnis2015}, but could also be caused by transiting bodies or compact dust clouds \citep[e.g.,][]{Scaringi2016,Ansdell2019}. We found fifteen light curves that clearly showed this pattern; a representative selection is displayed in Figure \ref{fig:selected_complex_dippers}. Measured peak-to-trough amplitudes ranged from $4-37\%$ for this class.

Due to the limited observation time of this program (36 hours total), we are largely able only to put a lower bound on the true duration of these dips. Furthermore, this limitation introduces a degeneracy between dipper substructure and transit candidates. STORM 67, 70, 199, 201, 253, and 264 all exhibited significant short-duration dips that may be due to transiting satellites (for a detailed analysis, see \citealt{Kotten2026}). Future observations with a longer observation window would be able to determine whether these objects are dippers, transiting exosatellite systems, complex periodic variables (CPVs; see Section \ref{sec:cpv}), or a combination of these through a periodicity analysis; transit events and CPVs are expected to be periodic, while dipper events will be quasi-periodic or aperiodic.

\subsection {Smooth dipper candidates}

\begin{figure}[]
\centering
\includegraphics[width=0.45\textwidth]{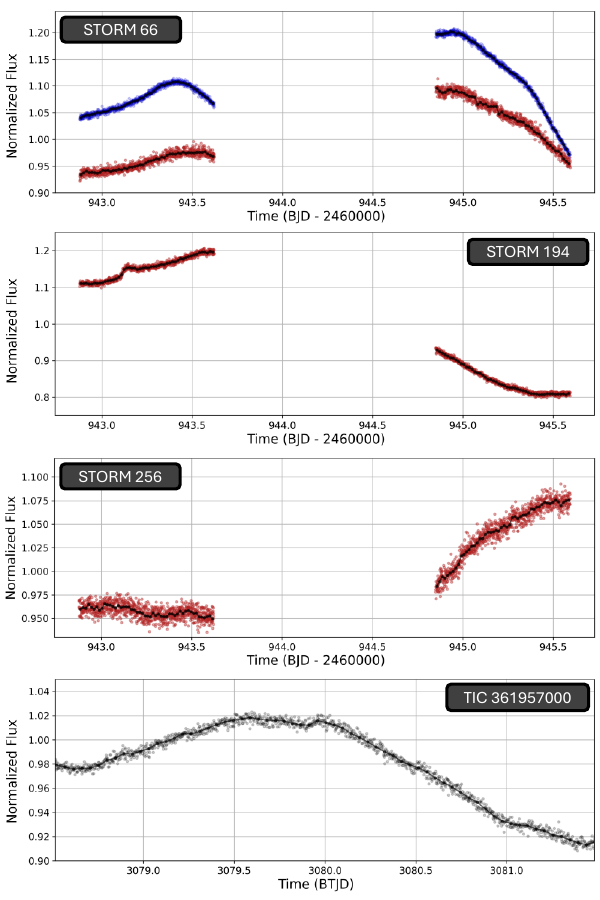}
\caption{Three STORM dipper candidates with a smooth light curve morphology compared with one known TESS dipper \citep{Tajiri2020, Capistrant2022} with such a morphology; the TESS light curve was obtained through \texttt{Lightkurve}, a Python package for Kepler and TESS data analysis \citep{Lightkurve2018}. When available, the F162M data are plotted 10\% above the F250M data for easier distinction.}
\label{fig:selected_smooth_dippers}
\end{figure}

Eight sources underwent large ($\geq 10\%$) flux dips with no visible substructure; these objects have smooth light curves with changes in their brightness trend occurring on the scale of many hours. A representative sample of such light curves is shown in Figure \ref{fig:selected_smooth_dippers}. We classify these objects as dipper candidates because other mechanisms (e.g., rotational variability) tend to produce lower amplitudes \citep[with rare substellar exceptions;][]{Radigan2012, Zhou2022}; however, we emphasize that more data are needed before a solid determination can be made. We provide a deeper analysis of possible explanations in Section \ref{sec:discussion}. Measured peak-to-trough amplitudes for this class range from 11\% to $44\%$.

\section{Discussion}
\label{sec:discussion}

\subsection{Membership}
\label{sec:membership}
Most of the candidates presented here are likely true members. \citet{Limbach2026} uses a reference field to estimate our contamination rate to be $\sim 5\%$. This is a conservative limit; the extreme extinction expected for our location in the central ONC means that the true limit may be even lower. We acknowledge that recent work has found that a majority of substellar candidates in the wider ONC (e.g., Jupiter Mass Binary Objects or JuMBOs; \citealt{PearsonMcCaughrean2023}) are background objects \citep{Luhman2025}. However, an inspection of the spatial distribution of the objects vetted by \citet{Luhman2025} reveals that true members significantly outnumber impostors in the innermost ONC, where member density and background extinction are high. Since our dipper candidates not only lie within this region, the majority are likely true members.

\subsection{Complex dippers or complex periodic variables?}
\label{sec:cpv}

Among mid to late M dwarf weak-line T Tauri stars, a new class of variability has been identified in recent years: complex periodic variables (CPVs). These objects present light curves with complexity similar to dippers, but typically present a strict periodicity (periods range from a few hours up to $\sim2$ days), stable structure between consecutive visits, a lack of IR excess at all wavelengths, and a low occurrence rate ($\lesssim 3\%$) \citep{Stauffer2017, Gunther2022, Bouma2024, Popinchalk2024}. Out of our fifteen complex dipper candidates --- light curves of which are shown in Figure \ref{fig:all_light_curves_complex} --- none show any obvious periodic features. Unfortunately, our incomplete phase coverage means that a CPV could in principle masquerade as a dipper if our two visits happen to have minimal phase coverage overlap.

However, given the fact that CPVs are known to have periods less than that of our observation window, it seems highly unlikely that our incomplete phase coverage would obscure such behavior for all of our objects. As such, we maintain our original classification of these sources as dipper candidates; that being said, until more data are collected we leave open the possibility that one or more of these objects may in truth be CPVs.

\subsection{Smooth dipper candidates}

A tentative explanation for the large flux dips experienced by these objects is that they are genuine dippers with dimming events caused by circum(sub)stellar material. The lack of complex substructure in these light curves has precedent in the literature (an example from \citealt{Tajiri2020, Capistrant2022} is shown in Figure \ref{fig:selected_smooth_dippers}). It is possible that these objects actually do exhibit substructure during some dips, but it has not been observed due to our limited temporal baseline. Alternatively, sharp features in the light curves could have been smoothed out by reprocessing of the light. There are indications that this may occur for some of our sources; see \citet{Ju2026} for a deeper discussion of this possibility as it pertains to flaring STORM objects. Another possibility is that substellar dippers have a different magnetic field configuration than higher-mass stellar dippers. A similar idea was proposed by \citet{McGinnis2015} to explain a potential lower incidence ($\sim10\%$) of dipping behavior among low-mass stars ($\leq 0.7M_\odot$). Given that data on late M dwarf dippers --- the closest analogs to the STORM dipper candidates --- are limited in photometric quality by the stars' low luminosities, it is possible such a different field configuration could lead to a different morphology distribution. However, without more data this remains speculation.

Evidence consistent with the circum(sub)stellar dust picture as a contributing mechanism comes from color-magnitude variation analysis, which we fully describe in Section \ref{sec:discussion:color_magnitude}. Out of the four smooth dipper candidates with dual-band coverage, three (STORM 62, 64, and 66) exhibit variations consistent with extinction by dust grains --- in line with the classical dipper model. However, these variations are also consistent with rotationally modulated color changes (see Section \ref{sec:reddening}). Time-series color data on more smooth dippers over a longer observational window would enable a deeper investigation into the occurrence and origin of this behavior.

Given our limited data, it remains highly possible that some of the candidate ``smooth dippers" we observe are primarily the result of rotational variability. The timescales of the observed dips are long enough to make this explanation plausible, and although most substellar objects with measured periods have amplitudes lower than 10\%, exceptions to this rule do exist, including VHS 1256 b \citep{Zhou2022, Tan2025} and 2MASS J21392676+0220226 \citep{Radigan2012}.

Moreover, our objects' youth (and resultant high temperatures and low surface gravities) puts them in a largely unexplored parameter regime, making rotationally modulated variability a viable alternative hypothesis for explaining these objects.

\subsection{Color-magnitude variation}
\label{sec:discussion:color_magnitude}

\begin{figure*}[t]
\centering
\includegraphics[width=\textwidth]{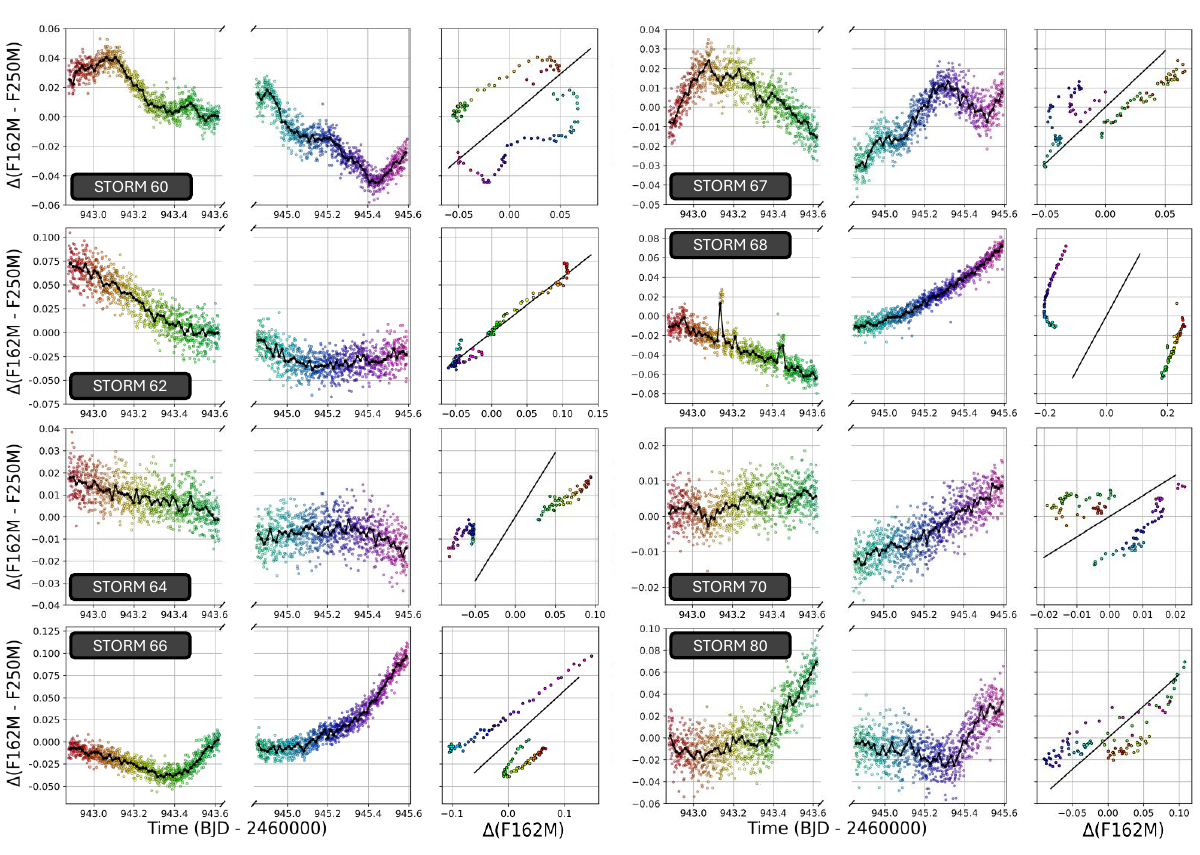}
\caption{Color variation diagrams for dual-band dipper candidates. Data point colors are assigned by time, with the earliest points being red and the latest being magenta. For each object, the left plot shows the evolution of its F162M -- F250M color over time, while the right plot shows the relationship between color and F162M magnitude. The black lines in the color-magnitude diagrams represent the slope corresponding to ISM grain extinction (0.58). Note that the apparent jumps for STORM 68 in Visit 1 are artifacts (see Appendix \ref{sec:lightcurves}).}
\label{fig:color_magnitude_variation}
\end{figure*}

The JWST GO 8155 program observed each of the 24 potential dippers presented in this paper in the F250M filter. Simultaneous observations with the F162M filter were obtained for only one-quarter of the field of view (see Figure 2 of \citealt{Limbach2026}), resulting in two-band observations for 8 of the 24 objects. From the results of \citet{Bredall2020}, we initially expected a spread of roughly linear color slopes for these dual-band candidates. However, our near-IR observations reveal that this population has a surprisingly rich diversity within the time-resolved near-IR color-extinction space. This diversity may be inherent to this poorly studied mass range; alternatively, it may be a consequence of the fact that F162M and F250M are at substantially longer wavelengths than the b, g, v, r, and i bands most commonly used for dipper monitoring. Color-magnitude diagrams (CMDs) are shown in Figure \ref{fig:color_magnitude_variation} where the first panel displays the object's light curve and the second displays the object's color variation against its F162M magnitude. In the following subsections, we analyze each morphology observed in these diagrams.

\subsubsection{Dust reddening?}
\label{sec:reddening}

STORM 60, 62, 64, 66, 67, and 70 all have CMDs containing linear reddening features with a color slope less than or equal to that of ISM dust (0.58; see Section \ref{sec:methods:cma}). This is consistent with the hypothesis that some of the observed dips we see are caused by circum(sub)stellar dust, as is expected for dipper phenomena. STORM 64 clearly exhibits a color slope less than 0.58, which suggests that if this object is a dipper, the dust grains causing its occultations would be larger than ISM grains; such findings have precedents in the dipper literature \citep{McGinnis2015, Bredall2020, Empey2025}. However, we emphasize that this behavior could also be caused by rotationally modulated variability from spots or asymmetric cloud cover. For instance, \citet{Biller2024} found that at 2.5 microns, the L/T dwarf WISE 1049 B exhibits variability similar in shape to that observed at 1.6 microns; crucially, the 2.5 micron variability had a lower amplitude, leading to color changes similar to those expected from true dipper variability.

\subsubsection{Bluing and extreme reddening}

All of the dipper candidates with CMD information, particularly STORM 60, 67, and 68, exhibit some amount of bluing during dips. This manifests as a negative slope in a CMD and suggests that there exists another mechanism at play in addition to dust extinction. Potential explanations include flare or accretion activity, rotational variability from spots or asymmetric clouds, variable disk emission, and variable grain distribution \citep{McGinnis2015}. Hot and cold spots have been found to be a major source of color changes in young stellar objects \citep{Kim2026}. Since the color-magnitude space is two-dimensional, a combination of two reddening mechanisms could in principle cause bluing (e.g., the case of an object entering an extinction-induced dip while spot reddening is decreasing).
 
STORM 68 (and a portion of STORM 66) contains a linear trend, but with a color slope more extreme than even ISM dust. As with bluing, under a dipper interpretation this behavior may be caused by a combination of dust extinction and some other mechanism like those listed above, but with our limited data we cannot draw a clear conclusion.

\subsubsection{A search for infrared excess}
\label{sec:discussion:irexcess}

\begin{figure}[]
\centering
\includegraphics[width=0.45\textwidth]{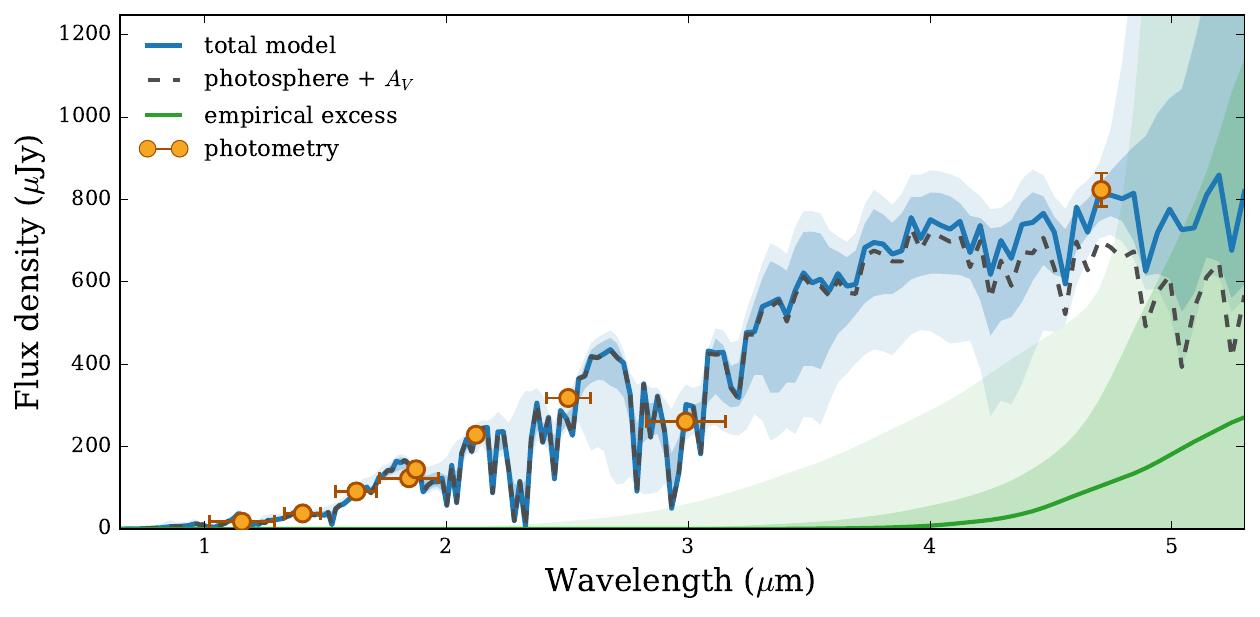}
\caption{Spectral energy distribution (SED) fit for the complex dipper candidate STORM 187 which allows, but does not require, a near-IR excess (green). A detailed explanation of the SED fitting is given in \citealt{Limbach2026}.}
\label{fig:STORM187SED}
\end{figure}

Past research has established a close connection between dipper-like behavior and observed infrared excesses originating from the presence of inner disk material \citep{Alencar2010, Bredall2020}. Given this established correlation, we searched for signs of infrared excess by performing a spectral energy distribution (SED) fit to available photometry. The SEDs for the majority of our objects do not require a near-IR excess (e.g. the STORM 273 SED, also our lowest mass dipper candidate -- $7.1^{+3.2}_{-2.1}$\,M$_{\rm J}$ -- is shown in Figure 6 of \citealt{Limbach2026}) to fit the available photometry, although some SEDs (e.g. STORM 187, shown in Figure \ref{fig:STORM187SED}) show tentative near-IR excesses. The IR excess peak for substellar objects is known to lie at longer wavelengths than those probed by the photometry used in our SED fits --- and is often not detectable in the near-infrared \citep{Riaz2012}. Given the significant uncertainties in our SED fits due to our lack of spectra, the fact that we do not detect disk emission at our near-IR wavelengths is therefore not surprising. We leave a more comprehensive analysis to future researchers with access to high-quality mid-IR photometry of the inner ONC. 

\subsection{Future exploration}

Our analysis is primarily limited by the short duration of the observations (36 hours total). Other large surveys for dipper objects have used continuous monitoring or multiple observing epochs spanning tens to hundreds of days \citep[e.g.][]{MoralesCalderon2011,Rodriguez2017,Hedges2018,  Capistrant2022}. Thus longer observations, ideally over multiple days at minimum, would allow for the categorization of our candidates' periodicity $Q$ and ultimately, through their asymmetry metric $M$, whether they are true dippers, stochastic variables, or bursters. A longer baseline would also allow us to definitively determine whether any of our candidates are actually complex periodic variables. These analyses would not only better place these objects within the context of the literature, but would allow us to look for trends between these classifications and the color-magnitude variation discussed above. 

Another limitation of our analysis is the lack of coverage for most STORM objects in F162M. As a result, color-magnitude variation can only be computed for a small handful of objects (dipper candidate or otherwise). Full coverage in multiple (2+) near-IR bands, in combination with a long observation window, would enable a deeper investigation into the correlation between light curve morphology, color-magnitude variation, and object characteristics. This may be achievable for much larger fields of view with future Roman observations of young star-forming regions by filter switching at a high cadence.

Although we have good reason to believe the majority of the GO 8155 objects are true ONC members, near-IR spectroscopy would be very helpful for confirming membership. Detailed spectra would also allow for more precise SED modeling and therefore significantly better mass constraints. Furthermore, although accretion-tracing $\mathrm{H_\alpha}$ measurements are difficult due to our objects' faint nature and significant extinction, near-IR spectroscopy may be able to constrain $\mathrm{Pa_\alpha}$ emission at 1.875 microns \citep[e.g.][]{Rogers2024}; this would enable future researchers to search for a correlation between accretion activity and light curve morphology.

Finally, as we discussed in Section \ref{sec:discussion:irexcess}, mid-IR photometry is essential to constraining the infrared excess for these objects and confirming the presence of inner disk material. JWST/MIRI is likely the best avenue for obtaining these --- most of the disk excess for planetary-mass objects and low-mass brown dwarfs is expected at wavelengths longer than 5 microns. In the absence of spectroscopy, positive disk detections would also provide additional evidence for both ONC membership and the possibility of dipper variability.

\section{Conclusion}
\label{sec:conclusion}

We conducted a blind search of the light curves of all 252 unsaturated objects in GO~8155 in order to identify substellar dipper candidates. We found 15 objects fitting the classical dipper morphology (irregular dips with hour-scale substructure), and a further 9 potential ``smooth" dippers with unexplained high-amplitude ($\geq 10\%$), substructure-free flux dips. Photometric retrievals coupled with evolutionary models suggest that some of these candidates may have masses as low as $\sim7 M_{\rm J}$. Our discovery of the first planetary-mass dipper candidates suggest that the magnetohydrodynamic processes associated with dipper behavior for young stars may also occur for young planetary-mass worlds.

Our analysis raised multiple questions that may be answerable with future observations:

\begin{itemize}
    \item What is the mechanism behind the smooth dipper morphology observed for some candidates? Is this behavior caused by the same MHD-driven dust obscuration phenomena as is the case for classical, higher-mass stellar dippers, or is this behavior driven by extreme rotational variability?
    \item What is the true occurrence rate of dippers at substellar masses? A longer observation window and knowledge of the true nature of smooth dipper candidates would allow for better constraints.
    \item Do substellar dippers have a different distribution of periodicity (Q) and asymmetry (M) compared to stellar dippers?
    \item For some of our objects with dual-band data, we observe linear trends consistent with dust obscuration in their CMDs. However, for many objects there appears to be some mechanism that can cause bluing with dimming and/or reddening with brightening. What is the origin of this behavior?
    \item Does the previously reported association between dipper behavior and IR excess persist for the substellar mass regime?
\end{itemize}

Ultimately, the GO~8155 observations represent a largely unexplored region of the young low-mass parameter space. More observations and modeling are essential for understanding these variability phenomena; in doing so, we will come one step closer to putting together the pieces needed to understand the formation, evolution, and circumsubstellar environments of brown dwarfs and planetary-mass worlds.

\begin{acknowledgments}

We thank the anonymous referee for the helpful suggestions they provided to strengthen our manuscript. This work is based on observations made with the NASA/ESA/CSA James Webb Space Telescope. The data presented in this paper were obtained from the Mikulski Archive for Space Telescopes (MAST) at the Space Telescope Science Institute. The specific GO~8155 observations analyzed can be accessed via \dataset[https://doi.org/10.17909/96w0-ds39]{https://doi.org/10.17909/96w0-ds39}. GTO~1256 JWST/NIRCam archival imaging of the ONC was used for supplemental photometry and can be accessed via \dataset[https://doi.org/10.17909/qb1v-fc62]{https://doi.org/10.17909/qb1v-fc62}.  STScI is operated by the Association of Universities for Research in Astronomy, Inc., under NASA contract NAS5–26555. Support to MAST for these data is provided by the NASA Office of Space Science via grant NAG5–7584 and by other grants and contracts. These observations are associated with program GO\,\#8155. Support for program GO\,\#8155 was provided by NASA through a grant from the Space Telescope Science Institute, which is operated by the Association of Universities for Research in Astronomy, Inc., under NASA contract NAS 5-03127.

This work has also made use of data from the European Space Agency (ESA) mission \emph{Gaia}\footnote{\url{https://www.cosmos.esa.int/gaia}}, processed by the \emph{Gaia} Data Processing and Analysis Consortium (DPAC)\footnote{\url{https://www.cosmos.esa.int/web/gaia/dpac/consortium}}.
M.D.F. is supported by an NSF Astronomy and Astrophysics Postdoctoral Fellowship under award AST2303911. 
M.J. acknowledges support from the NASA Wisconsin Space Grant Consortium through award \# RFP26\_9-0.
M.S.-F. acknowledges support from the Office of the Vice Chancellor for Research and Graduate Education at the University of Wisconsin--Madison with funding from the Wisconsin Alumni Research Foundation and the Heising-Simons Foundation through grant 2026-6822 (Unsolved Problems in Astrophysics Mentorship Network).
Resources for this project were provided in part by the Wisconsin Center for Origins Research at the University of Wisconsin--Madison. 
A.M.M. acknowledges the support of the European Research Council (ERC) Starting Grant (ExoPEA: 01164652).
This material is based upon work where B.K. and M.W. were supported by the National Science Foundation Graduate Research Fellowship Program under Grant No.~DGE 2241144 and 2240310, respectively. Any opinions, findings, and conclusions or recommendations expressed in this material are those of the author and do not necessarily reflect the views of the National Science Foundation.
\end{acknowledgments}

\facilities{JWST(NIRCam), MAST}

\software{\texttt{astropy} \citep{AstroPy2013,Astropy2018,Astropy2022}, \texttt{stPSF} \citep{stPSF}, \texttt{mpfit} \citep{Markwardt2009}, \texttt{Lightkurve} \citep{Lightkurve2018}}

\appendix

\section{Residual Analysis}
\label{sec:residuals}

\begin{figure*}[]
\centering
\includegraphics[width=\textwidth]{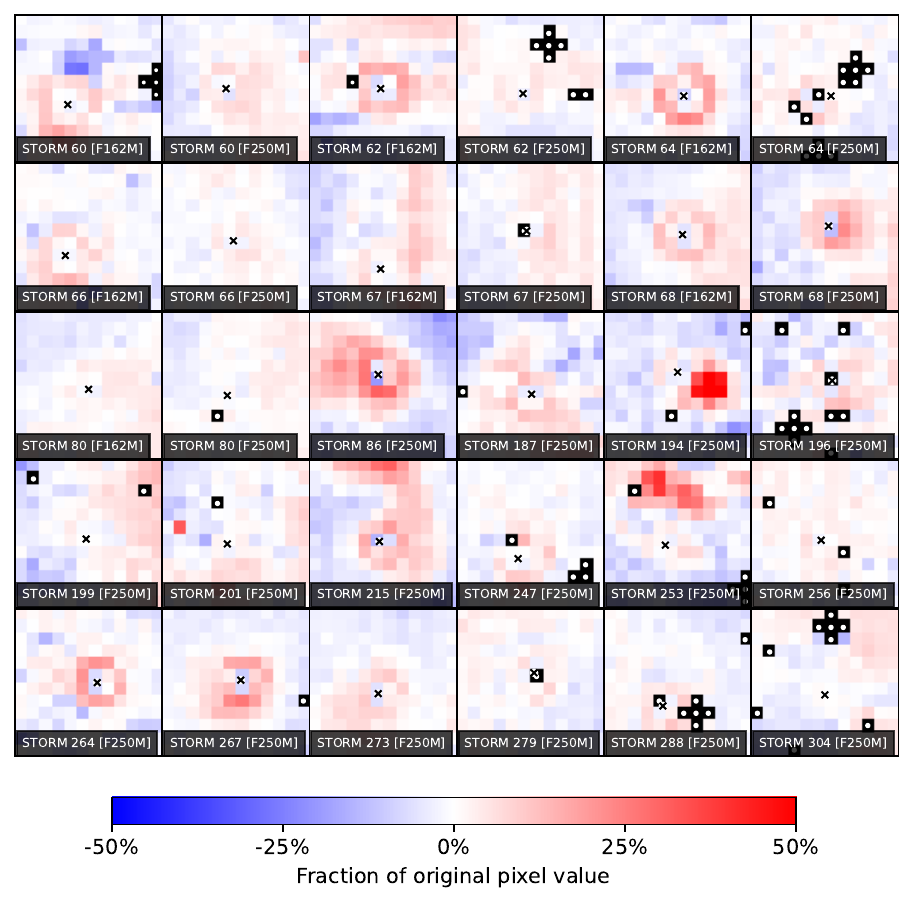}
\caption{Residuals of identified dipper sources for Visit 1 (taken as the median over all integrations); Visit 2 observations do not qualitatively differ. Cutouts are $13\times13$ pixels; note that the F250M pixel scale is twice as large as that of F162M. Positive residuals are red and negative residuals are blue; black pixels with white circles denote bad pixels or telegraphic pixels that were masked before fitting. The fitted location of each object is denoted by a black $\times$.}
\label{fig:all_residuals}
\end{figure*}

For all the dipper candidates identified in this paper other than the proplyd STORM 70, we subtracted the best-fit model (flat background + stPSF) from the median data for each filter and visit. The median data were computed as the NaN-excluded median over the 1000 integrations of the corresponding \texttt{*.rateints} file. The residuals for Visit 1 are presented in Figure \ref{fig:all_residuals}. The residuals for Visit 2 were qualitatively identical.

The remaining objects exhibit diverse residual morphology, including an object with a nearby diffraction spike (STORM 253) and an object with a close neighbor (STORM 194 with the nearby STORM 195). Furthermore, we find multiple objects with apparent extended emission (e.g., STORM 60, 64, 66, 68); the remainder of our sources exhibit noisy residuals or clear background emission. If real, the extended emissions could suggest the presence of disks \citep{Boccaletti2024}; alternative astrophysical possibilities include background nebulosity and companions below the diffraction limit.

We caution that the residuals featuring apparent extended emission may not be accurate. Our observations were not designed for residual analysis, and feature only one dither. One potential source of the excess residuals in F250M is the Brighter-Fatter Effect (BFE) known to affect JWST sensors. The detector physics of BFE is complex \citep{Argyriou2023}, but the idea is relatively simple: at a significant fraction of saturation, pixels accumulate enough electric charge to exert a repulsive force on any additional charge. This repulsion causes brighter point sources to have a wider PSF, leading to oversubtraction in the core and a ring of undersubtraction.

In-flight data suggest that the peak pixel brightness is reduced by approximately 1\% when it exceeds $\sim20\%$ of its full-well depth \citep{ThresholdBFE}. For our observations, objects with a pixel brightness of $\sim975$ DN/s ($\sim870$ DN/s) or higher will reach the full-well depth for the F162M B1 (F250M B5) detector by the end of each integration; in counts per second, this rate is $\sim 1960\ {\rm e^-/s}$ ($\sim 1540\ {\rm e^-/s}$). As such, a brightness of $\sim 195$ DN/s ($\sim175$ DN/s) is the approximate threshold where we should expect BFE to start playing a role. For Visit 1, all STORM objects --- with the exception of STORM 62 (F162M) and 80 (F162M, F250M) --- have peak pixel values above this threshold. This suggests that BFE effects are likely important for the majority of objects in our sample. STORM 62 has the best case for hidden excess emission for this reason. Other systematic effects that may affect our residuals include uncorrected 1/f noise, persistence effects (some objects saturate by the end of each ramp), and charge diffusion (\texttt{stPSF} assumes wavelength independence when calculating this, but real spectral energy distributions often have slopes).

The largest limitation of this analysis is our use of the Stage 1 \texttt{*.rateints} files; crucially, these files combine data from all unsaturated groups within any given integration (each GO~8155 integration nominally includes 5 groups). These unsaturated groups include BFE-affected data, especially toward the end of the integration. Although outside the scope of this paper, future work could use the Stage 1 \texttt{*.ramp} files, which preserve data from individual groups within each integration, to do a similar analysis with low-exposure time groups that are less susceptible to BFE. Future JWST programs with multi-dither observations would also enable a deeper exploration of whether these residuals are systematic or astrophysical in nature by obtaining sub-pixel sampling and performing double-PSF fitting \citep[][]{DeFurio2019, DeFurio2022, DeFurio2023, DeFurio2025, Calissendorff2023}.

\section{Additional Dipper Light Curves}
\label{sec:lightcurves}

\begin{figure*}[!]
\centering
\includegraphics[width=0.9\textwidth]{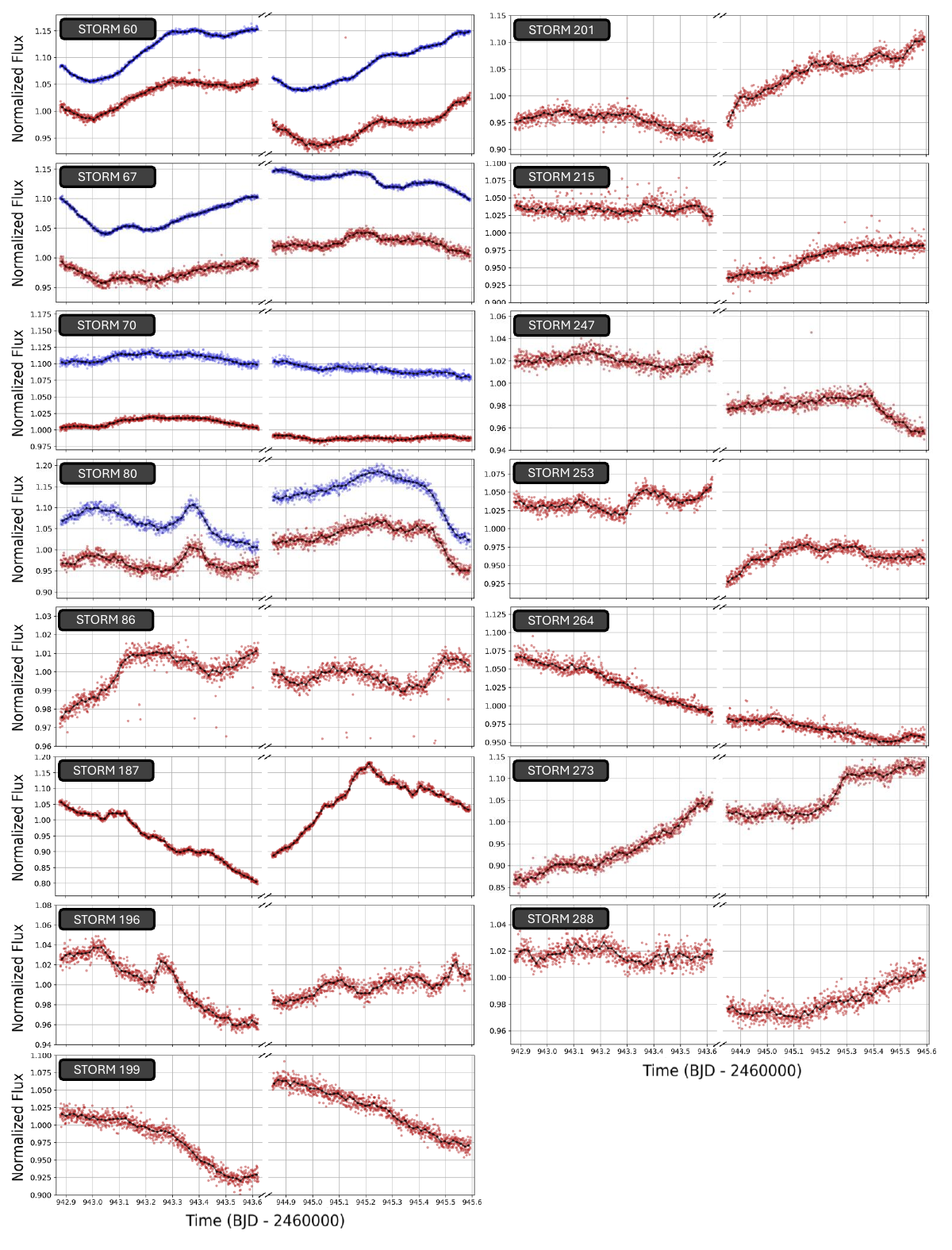}
\caption{All STORM complex dipper candidates. When available, the F162M data are plotted 10\% above the F250M data for easier distinction. Note that the light curves for STORM 70 are from the \texttt{OMG} pipeline \citep{Limbach2026}; the highly extended nature of this object led to difficulties fitting a consistent PSF.}
\label{fig:all_light_curves_complex}
\end{figure*}

\begin{figure*}[!]
\centering
\includegraphics[width=\textwidth]{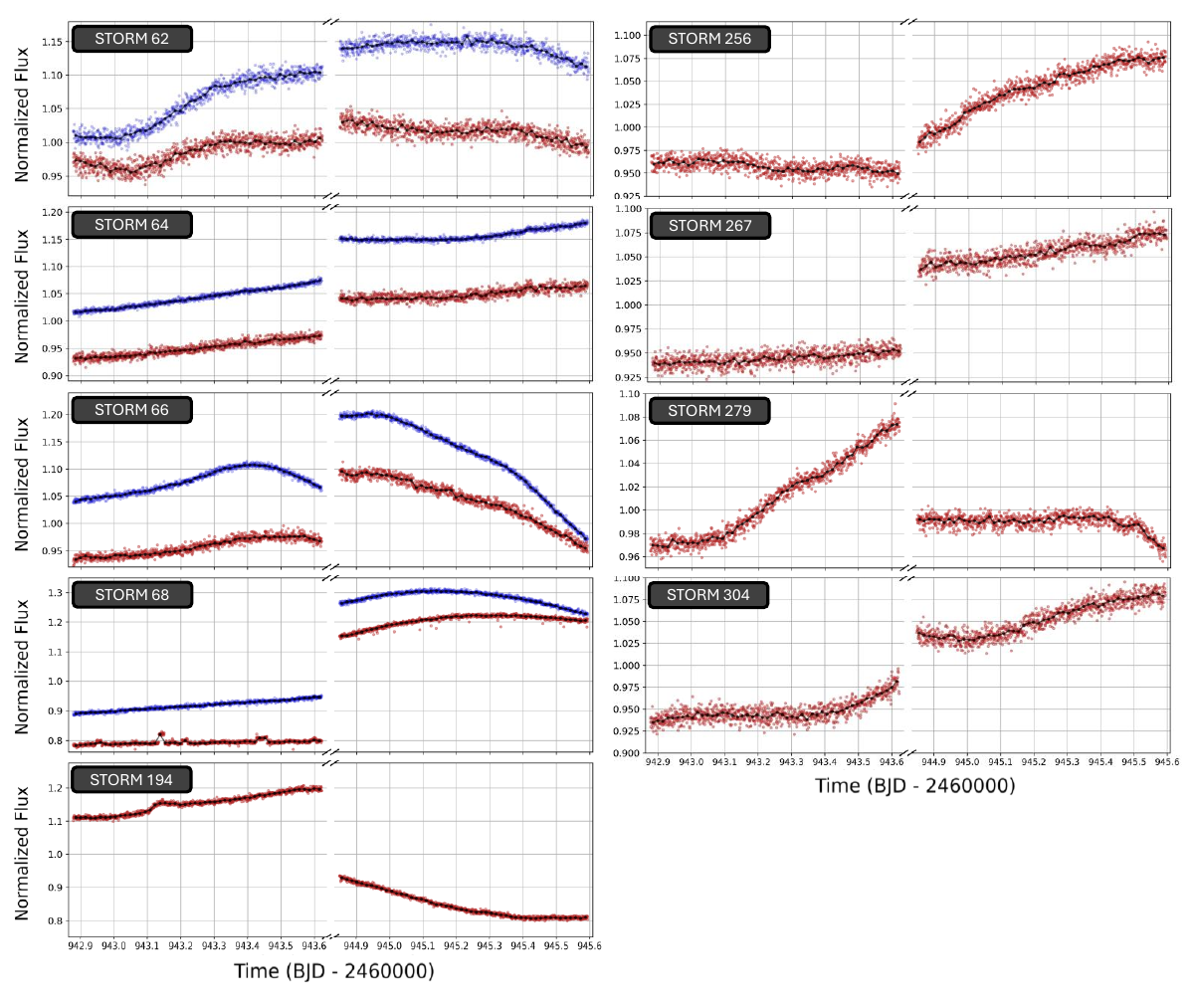}
\caption{All STORM smooth dipper candidates. When available, the F162M data are plotted 10\% above the F250M data for easier distinction. Note that the apparent features in F250M for STORM 68 (Visit 1) are artifacts; the majority of F250M pixels for this object were telegraphic, making a complete masking infeasible.}
\label{fig:all_light_curves_smooth}
\end{figure*}

In Figures \ref{fig:all_light_curves_complex} and \ref{fig:all_light_curves_smooth}, we present light curves for all of the candidate dipper sources identified in GO~8155. Note that the F250M STORM 68 Visit 1 light curve contains apparent features --- these are artifacts due to telegraphic pixels. Since a large cluster of telegraphic pixels fell on this object in F250M, masking out the offending pixels (as was done for other objects) was not possible. Additionally, the light curves for STORM 70 are from the \texttt{OMG} pipeline \citep{Limbach2026}; due to STORM 70's status as a proplyd, its extended emission led to difficulties fitting a consistent PSF with the standard pipeline used in this paper.

\bibliography{manuscript}{}
\bibliographystyle{aasjournalv7}

\end{document}